\documentclass[10pt,journal,compsoc]{IEEEtran}
\usepackage[T1]{fontenc}
\usepackage[utf8]{inputenc}
\usepackage{amsmath,amssymb,amsfonts}
\usepackage{graphicx,booktabs,array,multirow,tabularx}
\usepackage{url,xcolor,tikz,microtype}
\usepackage{enumitem}
\usepackage{etoolbox}
\AtBeginEnvironment{table}{\let\scshape\upshape}
\AtBeginEnvironment{table*}{\let\scshape\upshape}
\makeatletter
\def\subsubsection{\@startsection{subsubsection}{3}{\parindent}{0ex plus 0.1ex minus 0.1ex}{0ex}{\normalfont\normalsize\bfseries}}
\makeatother
\usepackage[nocompress]{cite}
\usepackage[hidelinks]{hyperref}
\hypersetup{pdftitle={RFGPT-S1: Toward System-One Radio-Frequency Language Models},pdfauthor={Hang Zou, Hao Zhang, Anis Bara, Brahim Mefgouda, Yuhuan Lu, Samson Lasaulce, Dongfang Xu, Jun Zhang, M\'erouane Debbah},pdfsubject={IEEE Transactions on Mobile Computing, submitted},pdfkeywords={RFGPT-S1, RF language model, system-one inference, low latency}}
\usetikzlibrary{arrows.meta,positioning,fit,calc,backgrounds}
\definecolor{navy}{HTML}{173E63}
\definecolor{teal}{HTML}{007F86}
\definecolor{gold}{HTML}{C58D1D}
\definecolor{lightblue}{HTML}{EAF1F8}
\definecolor{lightteal}{HTML}{E6F3F1}
\newcommand{\model}{RFGPT-S1}
\newcommand{\R}{\mathbb{R}}

\DeclareMathOperator*{\argmax}{arg\,max}

\newcolumntype{Y}{>{\raggedright\arraybackslash}X}
\setlist[itemize]{leftmargin=*,topsep=3pt,itemsep=2pt,parsep=0pt}
\setlist[enumerate]{leftmargin=*,topsep=3pt,itemsep=2pt,parsep=0pt}
\graphicspath{{figures/}}
\begin{document}
\bstctlcite{IEEEcontrol}
\title{RFGPT-S1: Toward System-One Radio-Frequency Language Models}
\author{Hang~Zou, Hao~Zhang, Anis~Bara, Brahim~Mefgouda, Yuhuan~Lu, Samson~Lasaulce, Dongfang~Xu, Jun~Zhang, and~M\'erouane~Debbah%
\IEEEcompsocitemizethanks{%
\IEEEcompsocthanksitem H. Zou, H. Zhang, A. Bara, B. Mefgouda, and M. Debbah are with the Research Institute for Digital Future, Khalifa University, 127788 Abu Dhabi, UAE.
\IEEEcompsocthanksitem Y. Lu is with Macao Polytechnic University, Macao SAR, China (corresponding author, e-mail: yhlu@mpu.edu.mo).
\IEEEcompsocthanksitem S. Lasaulce is with Universit\'{e} de Lorraine, CNRS, CRAN, F-54000 Nancy, France.
\IEEEcompsocthanksitem D. Xu is with the College of Artificial Intelligence, Nanjing University of Aeronautics and Astronautics, Nanjing, China.
\IEEEcompsocthanksitem H. Zou and J. Zhang are with the Department of Electronic and Computer Engineering, The Hong Kong University of Science and Technology, Clear Water Bay, Kowloon, Hong Kong.}}
\markboth{IEEE Transactions on Mobile Computing, submitted}{Zou \MakeLowercase{\textit{et al.}}: RFGPT-S1}
\IEEEtitleabstractindextext{%
\begin{abstract}
Artificial intelligence (AI)-native sixth-generation (6G) networks need broad and fast perception of the radio environment. Radio-frequency (RF) language models (RFLMs) cover many perception tasks with one model, but token-by-token generation keeps their latency an order of magnitude above radio-frame timescales and gives no probability per permitted answer. Many RF perception tasks have a finite answer space. We exploit this structure in RFGPT-S1, a system-one RFLM that replaces answer generation with a direct probabilistic decision. A single head shared across tasks maps the model's representation of an RF observation to a distribution over the permitted answers, for global decisions about the observation and local decisions about its signals. A two-stage conversion fine-tunes the backbone to identify the signal of each local decision, then fits the head on observations the backbone never saw, so that its probabilities are calibrated. RFGPT-S1 returns decisions \textbf{at radio-frame timescales}, \textbf{9 to 14 times} faster than autoregressive generation on an H200 and up to \textbf{31 times} faster than RF-GPT's original pipeline on a workstation-class graphics processing unit, while matching the accuracy of generation on 14 tasks. System-one decision models let AI-native networks act on foundation-model perception in real time, reserving slower generative reasoning for uncertain cases.
\end{abstract}
}
\maketitle
\IEEEdisplaynontitleabstractindextext
\IEEEpeerreviewmaketitle

\IEEEraisesectionheading{\section{Introduction}\label{sec:introduction}}
\IEEEPARstart{T}{he} sixth-generation (6G) research agenda envisions artificial intelligence (AI)-native networks that operate autonomously from high-level intents~\cite{shahid2025large,6gIntelligentNetwork2024}. This autonomy places AI inside the network's control loops, so its decisions must keep pace with the network itself: 6G targets hyper-reliable and low-latency communication~\cite{itu2160}, and many control functions act within a few radio frames, 10\,ms each in fifth-generation (5G) New Radio (NR)~\cite{nr38211}. Perceiving and managing the radio environment are central tasks of AI in these loops. In increasingly crowded and shared spectrum~\cite{uppermidband}, AI models must recognize which technologies occupy a band, how heavily they load it, and whether their transmissions overlap, and make many decisions on this basis within the same time budget. One model per task cannot cover this variety, so the network needs a unified model that handles many such tasks.

Foundation models promise such a model, yet each existing family covers only part of this need. Large language models (LLMs) specialized for telecommunications~\cite{telecomgpt,telecomgptr1,telellms,telcolm,wirelessllm,llm6g,teleqna} answer questions on standards and protocols, and support network design and operation, but they reason over text and do not perceive the radio signal itself. Wireless foundation models perceive it, learning representations of channels and received waveforms that transfer across tasks~\cite{lwm,wifo,lwmspectro,wavesfm}, but they are typically adapted to each downstream task through a task-specific head or fine-tuning. Radio-frequency (RF) language models (RFLMs) combine the two: they encode RF signals into the input space of an LLM and answer questions about them in language~\cite{rfgpt,rfanalyzer,seeingradio,pred}, so that a task is specified at inference time by the question rather than by a task-specific model.

An RFLM that serves the network faces three challenges. \textbf{The first challenge is generalization: the radio environment is open-ended and complex, so one model must handle tasks and environments that no task-specific pipeline can anticipate.} Since the task is given as a question, a new task needs no pipeline of its own, such as a task-specific head or a regularization term tuned for that task. Any faster or more reliable interface must keep this generality.

\textbf{The second challenge is latency: the radio environment changes within milliseconds, so a decision is useful only if it arrives before the environment has changed.} The time is spent across the whole pipeline: converting in-phase and quadrature (IQ) samples into model inputs, encoding the observation, reading the question, and writing the answer. An RFLM writes the answer one word piece at a time, so writing dominates for longer answers. Input preparation and encoding add substantial overhead as well, so reducing model size or output length alone cannot remove the bottleneck.

\textbf{The third challenge is confidence: a control loop acts on each decision without a human check, so each answer must come with a probability that matches how often such answers are correct.} Answers generated as text carry no such probability for other possible answers, and the probabilities that they do carry are often miscalibrated~\cite{guo2017}. A decision interface for such loops must therefore return a probability for every permitted answer.

Generation is the common obstacle to the last two challenges: after a prefill over the input, writing an answer costs one decoding step per further token\footnote{For modern LLMs, the \emph{prefill} processes the whole input in one parallel pass and outputs the first answer token, a word or word piece. \emph{Decoding} then generates the remaining tokens one by one.} and yields text without a probability for each permitted answer. Many RF questions, however, already specify a finite answer space. For such questions, the desired result is a value that a network controller can consume, whereas an autoregressive (AR) LLM represents that value as a token sequence and obtains it by text parsing. Dual-process theories of cognition pair a fast, intuitive system one with a slow, deliberate system two~\cite{kahneman2011thinking}. We use \emph{system one} (S1) to designate a bounded, non-autoregressive interface that directly estimates probabilities over all permitted values, which suits RF decisions that must be made within a few radio frames.

\begin{figure*}[t]
\centering
\includegraphics[width=\textwidth,trim=4 37 10 42,clip]{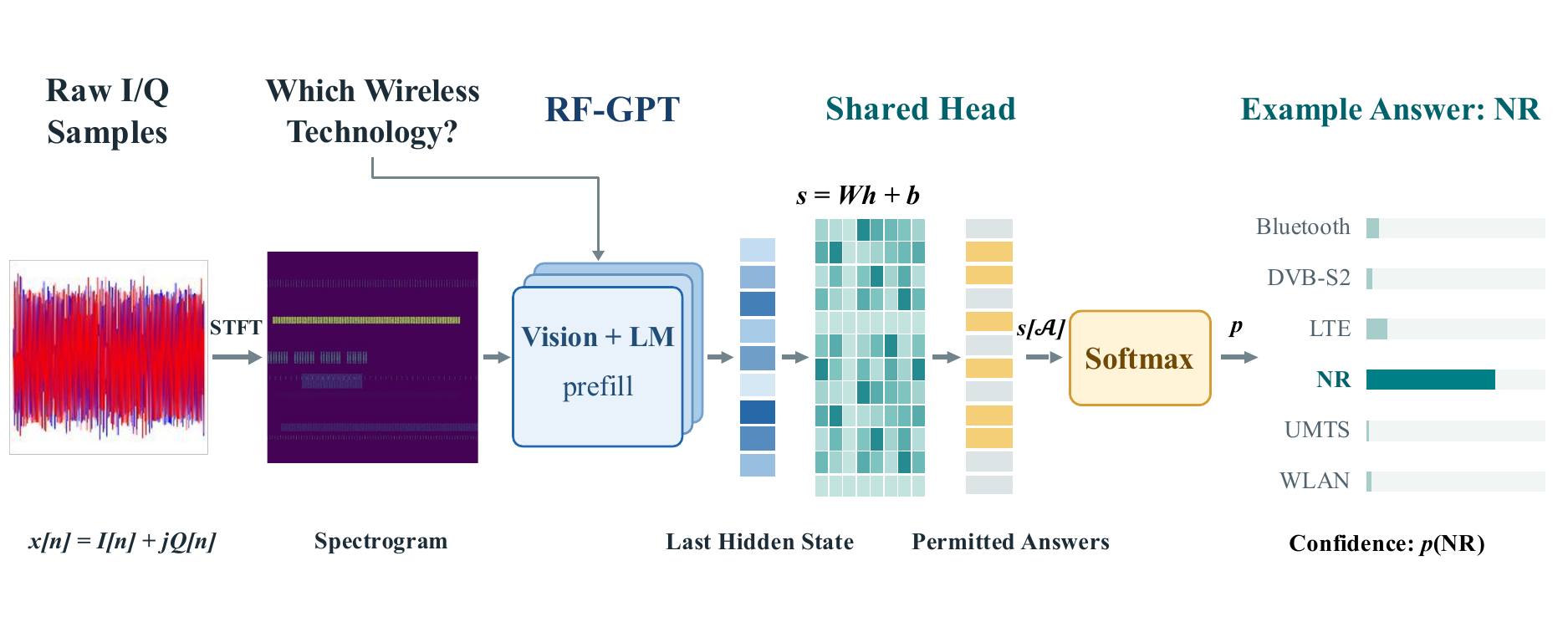}
\caption{End-to-end workflow of \model{}, from raw IQ samples to a typed decision. A short-time Fourier transform (STFT) renders the IQ samples as a spectrogram, which the vision encoder and language model (LM) of RF-GPT read with the question in one prefill. The new step replaces decoding: the shared head maps the last hidden state to one score per answer value, keeps the permitted answers, and a softmax returns a probability for each, the largest being the confidence.}
\label{fig:architecture}
\end{figure*}

We introduce \textbf{\model{}}, an RFLM that answers each question with a direct decision instead of generated text. As Fig.~\ref{fig:architecture} shows, a single head, shared by all tasks, maps its internal representation to a probability for each permitted answer. The same head answers global questions about a whole capture, such as which wireless technologies are present, and local questions about one signal within it, such as the modulation of the second signal, which are answered in parallel and combined into a structured result. This design meets the requirements of the three challenges. Generalization is kept because the pretrained RFLM is adapted rather than replaced. Latency drops because a decision needs a single pass over the input and no decoding, and optimizing the input and encoding steps further reduces the preprocessing overhead. Confidence becomes usable because the head is fit on observations the RFLM never saw during adaptation, so its probabilities closely match observed accuracy. Our contributions are fourfold:
\begin{enumerate}
\item \textbf{A system-one RF language model.} To the best of our knowledge, \model{} is the first system-one RFLM: one shared head makes both global and multiple local RF decisions without autoregressive answer generation.
\item \textbf{A general AR-to-S1 conversion procedure.} We develop a two-stage procedure that adapts an AR RFLM and then fits the shared head while keeping its RF capabilities. The converted model matches the accuracy of its AR backbone on average over the evaluated tasks, and it is more accurate than task-specific classifiers on structured decisions and better calibrated.
\item \textbf{Confidence estimates verified against empirical correctness.} The model returns a probability for every permitted answer at no extra cost. Because the head is fit on observations the backbone never saw, these probabilities agree with observed accuracy on most global and local decision types without any rescaling, so a controller can act on confident decisions and defer uncertain ones.
\item \textbf{Optimized inference at radio-frame timescales.} We combine graphics processing unit (GPU)-resident RF preprocessing, efficient encoding, and direct-state serving with the decision interface, so that decisions arrive within a few radio frames.
\end{enumerate}

 The rest of the paper is organized as follows. Section~\ref{sec:related} reviews related work, Section~\ref{sec:architecture} defines the decision interface, Section~\ref{sec:training} presents training and efficient inference, Section~\ref{sec:experiments} evaluates \model{}, and Section~\ref{sec:conclusion} concludes.

\section{Related Work}
\label{sec:related}

\subsection{Wireless Foundation Models}
Wireless foundation models learn representations that can be reused across downstream tasks and deployment conditions. We review three lines of this work.

\subsubsection{Channel representations and system heterogeneity}
Self-supervised wireless Transformer (SWiT) learning uses joint embeddings and physically motivated invariances to obtain channel representations for localization across different deployment conditions~\cite{swit}. The Large Wireless Model (LWM) uses masked channel modeling to obtain embeddings that support tasks such as beam prediction, line-of-sight identification, and beamforming~\cite{lwm}. WiFo extends this principle to spatial, temporal, and frequency structure in channel state information (CSI), supporting channel prediction under heterogeneous configurations~\cite{wifo}. Subsequent models extend them to CSI feedback~\cite{wifocf}, queries at arbitrary spatial--frequency coordinates~\cite{wifoinr}, noisy pilots~\cite{pilotwimae}, and joint communication and sensing~\cite{wifo2}. However, these models represent the propagation channel rather than the signals that occupy a band, so they do not address RF perception tasks such as technology recognition or overlap detection.

\subsubsection{Waveform and spectrogram representations}
Received-waveform models capture complementary information: the signal structure that identifies a transmitter, modulation, technology, or electromagnetic event. Masked spectrogram modeling pretrains on over-the-air observations and transfers to spectrum forecasting and segmentation~\cite{maskedradio}. LWM-Spectro combines masked and contrastive objectives with protocol-specific experts to learn baseband spectrogram representations~\cite{lwmspectro}. Direct IQ models avoid committing the representation to an image rendering. Contrastive radio representation learning demonstrates transfer from a shared encoder to modulation classification and angle-of-arrival estimation~\cite{multitaskradio}. IQFM develops this direction for multi-antenna IQ streams with task-aware augmentations and lightweight downstream adaptation~\cite{iqfm}. EMind addresses heterogeneous electromagnetic datasets through IQ tokenization, adaptive packing, and dataset-aware training, covering both recognition and signal-processing tasks~\cite{emind}. Radio-FM uses channel-aware processing and masked reconstruction to learn representations transferable across signal datasets and applications~\cite{radiofm}. The foundation model of Cheraghinia \emph{et al.}\ further examines technology recognition and localization using IQ and channel-impulse-response inputs under heterogeneous measurement conditions~\cite{wtrlocalfm}.

\subsubsection{Shared models across tasks and modalities}
WavesFM combines a shared visual Transformer with lightweight adaptation and prediction heads for communication, sensing, and localization~\cite{wavesfm}. Multimodal wireless foundation models extend shared representation learning across IQ and image-like wireless inputs~\cite{multimodalwfm}. LatentWave studies a joint-embedding predictive objective that predicts missing latent features instead of reconstructing every observed sample, including mechanisms for varying antenna configurations~\cite{latentwave}.

However, most of these models still require a task-specific head or task-specific fine-tuning for each downstream task, so the task is fixed at training time rather than specified by a question. The same holds for a bank of task-specific classifiers or a multitask classifier with a shared feature extractor and per-task output layers, which Section~\ref{sec:classical} compares with \model{}. The problem studied here starts from a different point: an RF-grounded language model that has already learned to interpret an observation under a question. RFGPT-S1 converts that joint capability into typed decisions with probabilities through a shared head and a common training procedure.

\subsection{RF-Specific LLMs and Multimodal Models}
\subsubsection{Domain knowledge and physical observations}
Telecommunications-specific language models adapt general language capabilities to telecom standards and engineering knowledge through domain pretraining, instruction tuning, and alignment~\cite{telecomgpt,telellms,telcolm}, and are evaluated with knowledge benchmarks and coupled with tool use~\cite{teleqna,wirelessllm}. Measurement-grounded RF decisions also require that the model connect its output to the physical observation available at the receiver.

\subsubsection{Radio--language alignment and prediction}
One route aligns RF measurements with language embeddings. SemanticRF trains signal and text encoders contrastively, enabling RF scene retrieval and attribute selection using natural-language descriptions~\cite{semanticrf}. Another route reuses a pretrained language backbone as a feature processor. RadioLLM employs prompt and token reprogramming together with frequency-attuned feature fusion, and its classification pathway applies a linear classifier to pooled language-model features~\cite{radiollm}. Neither converts a model trained to answer diverse RF questions into a shared typed-decision model.

Vision-language models offer a further connection by interpreting RF visualizations. Seeing Radio studies modulation recognition and explanations using time-series, spectrogram, and combined visual representations~\cite{seeingradio}. RF-GPT extends this approach to a common instruction interface for multiple RF understanding tasks using a vision-language backbone~\cite{rfgpt,qwen25vl}. PReD combines waveform, spectrum, spectrogram, and constellation views with electromagnetic instruction learning, extending perception and recognition to language-driven decision tasks~\cite{pred}. These models show that RF understanding can be conditioned on a question, but all of them return their answers as generated text, which costs one decoding step per token and gives no probability for each permitted answer.

BATok maps raw IQ observations into a bounded, content-dependent token sequence~\cite{batok}, RF-Analyzer studies synthetic-to-real transfer with live software-defined-radio observations~\cite{rfanalyzer}, and RFF-LLM distills a language-model teacher into a compact model for RF fingerprint identification~\cite{rffllm}. These works make the input cheaper, the evaluation more realistic, or the model smaller, but none of them turns the generated answers of an RFLM into direct decisions with probabilities, which is the step \model{} takes.

\subsection{System-One Decisions, Confidence, and Efficient Inference}
System-one models make the decision distribution a native output. Jev returns typed probabilistic decisions and uses reinforcement learning to calibrate them~\cite{jev}, and Rahimi \emph{et al.}\ apply it to receive-antenna selection and intent-conditioned radio-access-network slicing~\cite{systemonewireless}. Contrastive Language Models (CLMs) learn compatibility between separately encoded states and candidate actions through contrastive training, allowing candidate representations to be reused~\cite{clm}. RFGPT-S1 shares the aim of deciding without generating text, but obtains its system-one model by converting an existing AR RFLM, so its decisions rest on RF observations. Its shared head scores learned answer-value rows over a joint RF-and-question representation rather than separately encoded candidates, so one head serves every task and returns a probability for each permitted answer.

Modern LLM inference engines increasingly expose direct scoring interfaces. vLLM~\cite{pagedattention} and SGLang~\cite{sglang} support decision workloads through classification or selected next-token scores~\cite{vllmdecisions,sglangdecisions}. Such interfaces supply the serving path but not the model: RFGPT-S1 is served through vLLM, while its RF capabilities come from the backbone's representation and the trained head. Grammar-constrained generation, exemplified by XGrammar~\cite{xgrammar}, is the closest generative alternative: it guarantees valid output syntax but still decodes the answer token by token. The shared head of \model{} removes that decoding.

A probability interface also needs reliability assessment: neural classifiers can be miscalibrated even when accurate~\cite{guo2017}, language models give informative correctness estimates only under suitable formats~\cite{kadavath2022}, and selective classification acts only on confident predictions~\cite{selective2017}, so we compare confidence with observed correctness against an AR baseline.

Finally, response time also depends on how the model is executed: FlashAttention reduces attention-related memory movement~\cite{flashattention}, PagedAttention in vLLM pages the key-value cache to raise throughput~\cite{pagedattention}, and RadixAttention in SGLang reuses the cache of shared prefixes~\cite{sglang}. \model{} applies the same principle to the whole RF path.

\section{RFGPT-S1: Model Architecture}
\label{sec:architecture}
\subsection{RF Language Models and RF-GPT}
\label{sec:preliminaries}
We briefly recall basic concepts of RFLMs. An RFLM is a conditional language model that answers natural-language questions about an RF signal~\cite{rfgpt}. Let $x\in\mathbb C^{L}$ denote a complex baseband IQ sequence of $L$ samples, with $x[n]$ its $n$-th sample; we call it an RF observation. An RFLM encodes $x$ into a sequence of RF tokens, places them as a prefix before the question, and generates the answer token by token. For a question $q$ and an answer $a=(a_1,\ldots,a_T)$ of $T$ tokens, both sequences over the token vocabulary $\Sigma$ of the language model, the model defines the autoregressive distribution
\begin{equation}
 P(a\mid x,q)=\prod_{\tau=1}^{T}P(a_{\tau}\mid x,q,a_{<\tau}),
 \label{eq:rflm}
\end{equation}
so producing an answer requires $T$ sequential decoding steps after the input has been processed.

RF-GPT turns a vision-language model, pretrained on natural images, into an RFLM in two steps~\cite{rfgpt}. The first step makes an RF observation readable by the visual encoder. For the IQ sequence $x$, a short-time Fourier transform (STFT) with a real window $w$ that is zero outside $\{0,\ldots,F-1\}$, fast Fourier transform (FFT) size $F$, and hop size $\Delta$ gives the log-power spectrogram
\begin{equation}
 Z[\nu,\ell]=10\log_{10}\Bigl(\Bigl|\sum_{n=0}^{F-1}x[\ell\Delta+n]\,w[n]\,e^{-j2\pi\nu n/F}\Bigr|^{2}+\varepsilon\Bigr),
 \label{eq:spectrogram}
\end{equation}
where $\nu\in\{0,\ldots,F-1\}$ and $\ell\in\{0,\ldots,\lfloor(L-F)/\Delta\rfloor\}$ index frequency bins and time frames and $\varepsilon>0$ keeps the logarithm finite. Each spectrogram is scaled to its own range before a fixed colormap renders $Z$ as an image $I$, so a constant normalization of the transform, which would only shift $Z$, is omitted. The pretrained vision encoder $\mathcal E_{\mathrm v}$, a vision transformer, embeds the image patches, and an adapter $\phi$, a small multilayer perceptron (MLP) that also merges neighboring patch embeddings, maps the embeddings into the input space of the language model, giving $N$ RF tokens
\begin{equation}
 r_{1:N}=\phi\bigl(\mathcal E_{\mathrm v}(I)\bigr)\in\R^{N\times d},
 \label{eq:rf_tokens}
\end{equation}
where $d$ is the embedding width of the decoder-only language model, which is 2048 for both language models used in this paper. These tokens precede the question tokens, so the language model reads the observation as a prefix and generates the answer according to Eq.~\eqref{eq:rflm}.

The second step grounds the model in RF knowledge. Standards-compliant waveform generators produce synthetic RF scenes, and their exact configuration metadata is turned into question and answer pairs, forming an instruction dataset in which each question and answer is aligned with the RF observation it describes, without manual labels. RF-GPT is fine-tuned on this dataset with the standard autoregressive loss, the negative log-likelihood of Eq.~\eqref{eq:rflm} for the reference answers. The resulting RFLM answers RF questions by writing text with Eq.~\eqref{eq:rflm}. \model{} builds on the same model and input but changes how the answer is returned, which the next subsection formulates.

\subsection{Problem Formulation and System Overview}
Consider an RF observation $x$ and a question $q$ whose permitted answers form a finite set $\mathcal A$. The question may also list the candidate answers or give context for the task. A control loop needs a fast decision on $q$ together with its confidence. Generating the answer with Eq.~\eqref{eq:rflm} is slow, since it takes $T$ sequential decoding steps, and it returns a single answer as text, without a probability for the other permitted answers. The problem is therefore to assign a probability to every answer in $\mathcal A$ from one forward pass of the RFLM, so that the decision and its confidence are available as soon as the input has been processed. The observation enters through the RFLM's own input, which in RF-GPT is the spectrogram image of Eq.~\eqref{eq:spectrogram}, and the task is set by the question, so the interface depends on neither a particular signal format nor a particular task.

Each permitted answer is typed: it has an application-specific meaning, such as a technology label, a count, a Boolean value, or a parameter category, for example the subcarrier spacing of an NR carrier. Let $\mathcal V$ be the vocabulary of values learned by the shared head, with $M=|\mathcal V|$ values. Each request selects $\mathcal A\subseteq\mathcal V$ according to its output schema. This formulation supports different questions and answer types within one model. We assume that $\mathcal V$ contains the answer values of all RF tasks of interest. RF answers come from finite sets that standards and signal models define, such as technologies, modulations, and parameter values, so the vocabulary is closed even though the radio environment is not.

Let $\psi$ denote the RFLM computation that processes the observation and question up to the start of the answer. It includes the input encoder, the multimodal interface, the language-model prefill, and the final normalization before the output layer. Its output is the \textbf{\emph{last hidden state}}, the last-layer state at the final prompt token:
\begin{equation}
 h=\psi(x,q),\qquad h\in\R^d.
 \label{eq:feature}
\end{equation}
The RFLM writes the first token of its answer from $h$: its language-model head maps $h$ to that token's distribution. The information about the RF observation that the question asks for is therefore already implicit in $h$, and decoding only spells it out token by token. \model{} reads the decision directly from $h$ instead, which is the core principle of the system-one model. Restricting the language-model head to the first tokens of the permitted answers would also give a distribution in one pass, but answers can share their first token, such as IEEE 802.11ax and IEEE 802.11be. Scoring each whole answer instead takes one pass per permitted answer, so \model{} gives every answer value a row of its own in a separate head.

Since $h$ is obtained for one question, a forward pass yields one decision, and how a task maps onto decisions depends on its answer. A \emph{global decision} concerns the observation as a whole and needs a single question, such as which wireless technologies are present. Many RF tasks instead ask for a structured answer about several signals in one capture, such as the modulation of every signal or the overlap of each pair of signals. Generation writes such an answer as one long sequence, whereas \model{} splits it into \emph{local decisions}, one per signal or pair, each asked by its own question and answered by the same head. Local decisions therefore need a way to name their target, to be answered together, and to be assembled into the structured answer, as the next two subsections describe.

\subsection{Global Decisions}
Let $W\in\R^{M\times d}$ and $b\in\R^M$ be the weight matrix and bias of the shared head, which is linear. Its score vector is
\begin{equation}
 s=Wh+b.
 \label{eq:head}
\end{equation}
Each row corresponds to a value in $\mathcal V$ through a stored mapping. Write $s(v;x,q)$ for the score associated with value $v$, which depends on $x$ and $q$ through $h=\psi(x,q)$ in Eq.~\eqref{eq:feature}, and let $v'$ range over the permitted values. Selecting the rows corresponding to $\mathcal A$ and applying a softmax gives the probability that $v$ is the correct answer to $q$ about $x$:
\begin{equation}
 p(v\mid x,q)=\frac{\exp(s(v;x,q))}{\displaystyle\sum_{v'\in\mathcal A}\exp(s(v';x,q))},
 \qquad v\in\mathcal A.
 \label{eq:probability}
\end{equation}
We write $p(v)$ when $x$ and $q$ are clear from context; unlike the token distribution $P$ of Eq.~\eqref{eq:rflm}, $p$ is defined over whole answers in $\mathcal A$. Values outside $\mathcal A$ are excluded before normalization, so the returned distribution sums to one over exactly the permitted answers.

The decision is the most probable permitted answer, and its probability serves as the confidence:
\begin{equation}
 \widehat{v}=\argmax_{v\in\mathcal A}p(v),\qquad c=p(\widehat{v}).
 \label{eq:decision}
\end{equation}
A network controller can use these outputs without parsing. Questions with several output fields can be decomposed into separate typed requests and assembled according to the application schema. Each request costs a single prefill and the small shared head, with no decoding. Whether the returned probabilities agree with observed accuracy is an empirical question, which Section~\ref{sec:calibration} examines.

\subsection{Multiple Local Decisions}
The global decision returns one value per question. A structured answer, such as the modulation of every signal in a wideband capture or the overlap of each pair of signals, instead contains several decisions, one per signal or pair. Let $K$ be the number of local requests, let $k\in\{1,\ldots,K\}$ index them, and let $q_1,\ldots,q_K$ identify their targets. The application defines an unambiguous reference convention, such as the time order within a capture, and assigns a permitted answer set to each question. Applying the same head to each request in parallel produces a value $\widehat{v}_k$ and confidence $c_k$ for request $k$. A deterministic assembly function $g$ converts the local values into the structured answer $\widehat{y}$:
\begin{equation}
 \widehat{y}=g(\widehat{v}_1,\ldots,\widehat{v}_K).
 \label{eq:reconstruction}
\end{equation}
The function $g$ specifies the required field ordering and the treatment of absent entities. The task schema determines the number and meaning of requests.

Wideband modulation classification provides one example: an indexed question asks for the modulation of a specified signal, and the answers form a modulation list. When the interface reserves a maximum number of signal positions, a learned ``no such signal'' value handles unused positions. Wideband overlap detection provides another example: questions refer to specified signal pairs and are answered with overlap categories or with separate time and frequency overlap levels. These examples cover per-signal and per-pair decisions; they do not restrict the framework to these tasks or to a particular number of signals.

The local requests share the RF observation, so the observation is encoded once and reused. Their questions remain distinct, and each obtains its own last hidden state through Eq.~\eqref{eq:feature}. Because no request depends on the answer of another, the requests can be processed together. Each local decision keeps its own confidence, so a controller can act on the confident parts of a structured answer and recheck only the uncertain ones.

\section{RFGPT-S1: Training and Efficient Inference}
\label{sec:training}
Section~\ref{sec:architecture} described what \model{} computes from a given backbone. This section explains how an existing AR RFLM is converted into \model{} and how its decisions are delivered within a few radio frames: we first present the two-stage training procedure, then the interpretation of its confidence, and finally the infrastructure optimizations that make each decision fast.

\subsection{General AR-to-S1 Training Procedure}
The AR-to-S1 conversion separates adapting the representation from fitting the probabilistic head. It requires a pretrained AR RFLM exposing its last hidden state and supervised examples of the desired decisions. The backbone is first adapted to the decision questions, then frozen while the shared head is fit on fresh observations. The last hidden states can therefore be computed once and cached during head fitting.

\subsubsection{Backbone adaptation}
The last hidden state must contain enough information to distinguish the permitted answers. A pretrained RFLM may already meet this requirement for some global questions, and adaptation can then be skipped. For local decisions, adaptation teaches the model to link an indexed question to the signal or pair it refers to, without relying on previously generated tokens.

Let $\mathcal D$ be the adaptation distribution over observations $x$, questions $q$, and target answers $a$, with $T$, $a_{\tau}$ and $a_{<\tau}$ as in Eq.~\eqref{eq:rflm}. Adaptation is supervised fine-tuning (SFT) on $\mathcal D$, which minimizes the autoregressive loss
\begin{equation}
 \mathcal L_{\mathrm{SFT}}
 =-\mathbb E_{(x,q,a)\sim\mathcal D}
 \left[\sum_{\tau=1}^{T}\log P(a_{\tau}\mid x,q,a_{<\tau})\right].
 \label{eq:sft}
\end{equation}
Teacher forcing supplies the preceding target tokens during this training stage. Although adaptation trains on whole answers, deployment reads only the last hidden state $h$ of Eq.~\eqref{eq:feature}, before any answer token.

The adaptation distribution $\mathcal D$ combines the new decision questions with examples of the capabilities to be retained. For structured tasks, annotated answers are converted into local question--answer records using the same reference and assembly conventions as at inference. Mixing global and local records reduces the risk that specialization to indexed questions displaces existing capabilities. Because input resolution is the main lever on encoding and prefill latency, as Section~\ref{sec:infra} explains, adaptation trains the backbone on a wide range of image resolutions, so that a deployment can choose its latency operating point without retraining.

\subsubsection{Shared-head fitting}
Once adapted, the backbone is frozen, and the head is fit on a head-fitting distribution $\mathcal H$ over $(x,q,\mathcal A,y)$, separate from $\mathcal D$, where $y\in\mathcal A$ is the correct typed value. The head learns to place probability on the correct value by minimizing, over $W$ and $b$ only,
\begin{equation}
 \mathcal L_{\mathrm{head}}
 =-\mathbb E_{(x,q,\mathcal A,y)\sim\mathcal H}\log p(y),
 \label{eq:headloss}
\end{equation}
with $p$ given by Eq.~\eqref{eq:probability}. Training examples are sampled by first balancing the decision types and then selecting examples within each type. This prevents tasks yielding many local questions per observation from dominating those with a single global answer.

The head-fitting observations are disjoint from backbone-adaptation observations. This separation is needed because last hidden states of the backbone's own training observations can present an overly easy classification problem, encouraging confidence that does not transfer to new observations.
The same adapted backbone can also support different deployment resolutions, with last hidden states and head parameters fit for each resolution.

\subsection{Confidence Estimation and Interpretation}
The confidence $c$ of Eq.~\eqref{eq:decision} is useful to a controller only if it matches how often the decision is correct. Let $y$ be the correct typed value for a request. Across the deployment distribution, perfect top-label calibration requires predictions with confidence $u$ to be correct with probability $u$~\cite{guo2017}:
\begin{equation}
 \Pr(\widehat{v}=y\mid c=u)=u.
 \label{eq:calibration}
\end{equation}
For example, predictions made with confidence 0.8 should be correct 80\% of the time. Calibration is therefore measured over groups of predictions with similar confidence, since a single label shows only whether one prediction is correct.

A deployment can use confidence to accept a decision or defer it to a more expensive analysis. Calibration measures whether the numerical confidence agrees with observed correctness, using reliability diagrams or the expected calibration error (ECE), and is checked for every decision type. The typed probability interface supplies this confidence with every decision, without an extra step that asks the model to state it.

\subsection{Infrastructure Optimization and Inference Execution}
\label{sec:infra}
Removing the decoding loop is necessary but not sufficient for decisions within a few radio frames: input preparation, encoding, and prefill remain, and in an unoptimized pipeline they alone take tens of milliseconds. We first model the latency of one answer along these stages and then reduce each stage in turn, through GPU-resident input processing, efficient representation computation, and serving that returns the last hidden state directly.

\subsubsection{Latency model}
The cost of one answer divides along these stages. For an observation encoded into the $N$ RF tokens of Eq.~\eqref{eq:rf_tokens} and a question of $N_q$ tokens, an AR answer of $T$ tokens takes
\begin{equation}
 t_{\mathrm{AR}}=t_{\mathrm{in}}+t_{\mathrm{enc}}(N)+t_{\mathrm{pre}}(N+N_q)+(T-1)\,t_{\mathrm{dec}},
 \label{eq:latency-ar}
\end{equation}
where $t_{\mathrm{in}}$ is the input preparation, $t_{\mathrm{enc}}$ the encoding of the observation, $t_{\mathrm{pre}}$ the language-model prefill, which also yields the first answer token, and $t_{\mathrm{dec}}$ the time of each subsequent decoding step. A system-one decision replaces the decoding steps with the head of Eq.~\eqref{eq:head},
\begin{equation}
 t_{\mathrm{S1}}=t_{\mathrm{in}}+t_{\mathrm{enc}}(N)+t_{\mathrm{pre}}(N+N_q)+t_{\mathrm{head}},
 \label{eq:latency-s1}
\end{equation}
where $t_{\mathrm{head}}$, a single small matrix product, is negligible. Their ratio is
\begin{equation}
 \frac{t_{\mathrm{AR}}}{t_{\mathrm{S1}}}\approx1+\frac{(T-1)\,t_{\mathrm{dec}}}{t_{\mathrm{in}}+t_{\mathrm{enc}}(N)+t_{\mathrm{pre}}(N+N_q)}.
 \label{eq:speedup}
\end{equation}

Equation~\eqref{eq:speedup} separates the cost that a direct decision removes, the $T-1$ decoding steps in the numerator, from the cost that both modes share, the stages before the first answer token in the denominator. It identifies three factors behind the advantage of \model{}. First, the gain grows linearly with the answer length $T$, so structured answers such as signal lists benefit most, as Fig.~\ref{fig:scene-signals} shows, and so would reasoning models that write long chains of thought. Second, it grows with the cost $t_{\mathrm{dec}}$ of each decoding step, which Eq.~\eqref{eq:decode-step} ties to the memory bandwidth of the device, so the advantage is larger on a slower device, as Fig.~\ref{fig:edge} shows. Third, it grows as the shared stages are optimized, because a smaller denominator magnifies the decoding cost that is removed, so the input and representation optimizations and the direct decision reinforce each other, as Fig.~\ref{fig:latency} shows. Only for a single-token answer does the ratio approach one, and even then the head returns a probability for every permitted answer rather than a single sampled token.

Each decoding step is limited by memory traffic, since it reads the language-model weights once,
\begin{equation}
 t_{\mathrm{dec}}\approx t_0+\frac{m_{\mathrm w}}{\beta},
 \label{eq:decode-step}
\end{equation}
where $m_{\mathrm w}$ is the number of bytes read per step, $\beta$ the memory bandwidth of the device, and $t_0$ a fixed per-step overhead. The prefill processes all of its tokens in parallel and is limited by compute. A device with less memory bandwidth therefore slows decoding more than prefill, which increases the advantage of the direct decision in Eq.~\eqref{eq:speedup}.

Generation itself can be accelerated. Reduced-precision weights lower $m_{\mathrm w}$ in Eq.~\eqref{eq:decode-step}, speculative decoding drafts several tokens and verifies them in a single step, which lowers the number of decoding steps~\cite{leviathan2023speculative,chen2023speculative}, and concise output formats lower $T$. These techniques shorten the decoding term of Eq.~\eqref{eq:latency-ar} but cannot remove it: each remaining step still incurs the fixed overhead $t_0$, and the answer must still be parsed. They therefore speed up the AR comparator, while the direct decision removes the decoding term completely.

When $K$ local questions concern one observation, the observation is prepared and encoded once, and the $K$ question prefills $t_{\mathrm{pre},k}$ run as one batch over its RF tokens, whereas generation writes the whole structured answer of $T_{\mathrm{list}}$ tokens:
\begin{equation}
 \begin{gathered}
 t_{\mathrm{S1}}^{\mathrm{scene}}\approx t_{\mathrm{in}}+t_{\mathrm{enc}}(N)+\sum_{k=1}^{K}t_{\mathrm{pre},k},\\
 t_{\mathrm{AR}}^{\mathrm{list}}=t_{\mathrm{AR}}\big|_{T=T_{\mathrm{list}}}.
 \end{gathered}
 \label{eq:latency-scene}
\end{equation}
In these terms, GPU-resident input processing reduces $t_{\mathrm{in}}$, efficient representation computation reduces $t_{\mathrm{enc}}$ and $t_{\mathrm{pre}}$, and direct-state serving reduces the cost of the $K$ local questions in Eq.~\eqref{eq:latency-scene}. The following parts reduce these terms in the order in which a request meets them.

\subsubsection{GPU-resident RF input processing}
We start with the first term of Eqs.~\eqref{eq:latency-ar} and~\eqref{eq:latency-s1}, $t_{\mathrm{in}}$. Input preparation turns the IQ sequence into the image tensor consumed by the encoder, $t_{\mathrm{in}}=t_{\mathrm{stft}}+t_{\mathrm{render}}+t_{\mathrm{io}}$, where $t_{\mathrm{stft}}$ computes Eq.~\eqref{eq:spectrogram}, $t_{\mathrm{render}}$ applies the colormap and the resize, and $t_{\mathrm{io}}$ covers image-file encoding and decoding and the copies from host to device. A conventional pipeline runs the three terms one after another on the central processing unit (CPU) and then copies the image to the GPU. Instead, we compute the STFT, the colormap, and the resize on the GPU and pass the resulting tensor to the serving engine in place of an image file, which removes image-file encoding and decoding from $t_{\mathrm{io}}$ and parallelizes the other two terms. Since $t_{\mathrm{in}}$ appears in both Eqs.~\eqref{eq:latency-ar} and~\eqref{eq:latency-s1}, this optimization speeds up AR inference as much as system-one inference, and by Eq.~\eqref{eq:speedup} it raises the relative gain of the direct decision.

\subsubsection{Efficient representation computation}
The next two terms, $t_{\mathrm{enc}}$ and $t_{\mathrm{pre}}$, both depend on the number $N$ of RF tokens in Eq.~\eqref{eq:rf_tokens}, which grows with the image resolution. A patch-based vision encoder splits an image of $\rho\times\rho$ pixels into patches of $\kappa\times\kappa$ pixels, and its adapter merges each $\mu\times\mu$ block of patch embeddings into one RF token, so
\begin{equation}
 N=\Bigl(\frac{\rho}{\mu\kappa}\Bigr)^{2},
 \label{eq:token-count}
\end{equation}
with $\rho$ rounded to a multiple of $\mu$$\kappa$ and $N$ clipped to the encoder's minimum and maximum token counts, if it has them. Image resolution therefore sets the workload of both $t_{\mathrm{enc}}(N)$ and $t_{\mathrm{pre}}(N+N_q)$. Because the backbone is adapted to a range of image resolutions, a deployment can choose its resolution without retraining, at a small cost in accuracy, as Table~\ref{tab:base-model} shows. Reducing the image before the encoder lowers both $t_{\mathrm{enc}}$ and $t_{\mathrm{pre}}$, whereas pruning tokens after the encoder lowers only $t_{\mathrm{pre}}$, so \model{} reduces the image rather than the token sequence.

Run operation by operation, the encoder is a long sequence of small kernels whose launch overhead can dominate $t_{\mathrm{enc}}$ and hide its dependence on $N$. Compiling the encoder fuses its kernels~\cite{pytorchcompile}, and where the serving engine allows it, the compiled encoder is replayed as a CUDA graph, a recorded kernel sequence launched at once, for each supported input shape. Together they remove most of the launch overhead, so the encoding time $t_{\mathrm{enc}}$ again scales with $N$.

\subsubsection{Direct-state serving and shared computation}
The remaining terms are the head and, for an observation with $K$ local questions, their prefills. The serving engine, built on vLLM~\cite{pagedattention}, runs the prefill of Eq.~\eqref{eq:latency-s1} and returns the last hidden state instead of a sampled token. The head then applies Eqs.~\eqref{eq:head} and~\eqref{eq:probability} and returns a typed value with its probability, so no decoding loop runs and $t_{\mathrm{head}}$ is a single matrix product with $W$. The $K$ local questions of an observation are sent in one call: the engine's encoder cache reuses the encoded observation, its prefix cache reuses the key-value entries of the shared prefix where the backbone supports it, and the $K$ prefills of Eq.~\eqref{eq:latency-scene} are scheduled as one batch.

\section{Experimental Results}
\label{sec:experiments}

\subsection{Experimental Setup}
\label{sec:setup}
We evaluate \model{} on the 14 tasks of the five RF-GPT benchmarks~\cite{rfgpt}: wireless technology recognition (WTR), wideband overlap detection (WBOD), wideband modulation classification (WBMC), wireless local area network (WLAN) user counting (WNUC) for IEEE 802.11ax and 802.11be, and NR information extraction. These are RF-GPT's benchmarks with its training and test sets, built from synthetic captures of standards-compliant waveform generators. They map onto 17 decision types: 11 global types, three per-signal WBMC types queried at five signal positions, and three per-pair WBOD types. We use two backbones, Qwen2.5-VL-3B~\cite{qwen25vl} as in RF-GPT-3B and LFM2.5-VL-1.6B~\cite{amini2025lfm2}, both converted with the same procedure and data; results use Qwen2.5-VL-3B unless stated otherwise. The shared head is fit on 36,000 freshly generated scenes, from the same generators with new random seeds, that the backbone never saw, or on the benchmark training records for the three global types without fresh scenes. We compare with RF-GPT-3B fine-tuned on the benchmark training sets and with generation by the adapted backbone itself, both decoding greedily, and take the probability of a generated token sequence as its confidence.

Unless stated otherwise, all models run on one NVIDIA H200 GPU with vLLM~0.21~\cite{pagedattention} and one CPU core. Inference latency is measured from the input in memory to the returned decision, without the RF front end or transport. It is the median over at least 100 requests at concurrency one, each on a new capture. \model{} targets any GPU close to the receiver, from a server at a base-station site to an edge device such as a spectrum sensor or a user equipment with an embedded GPU. Its gain over generation grows as memory bandwidth drops, as Eq.~\eqref{eq:decode-step} predicts and Section~\ref{sec:edge} confirms on a workstation-class GPU, so it is expected to be largest on edge devices.

Each benchmark is scored with its metric from~\cite{rfgpt}. Calibration uses the ECE over $B=15$ equal-width confidence bins,
\begin{equation}
 \mathrm{ECE}=\sum_{z=1}^{B}\frac{|\mathcal S_{z}|}{|\mathcal S|}\,\bigl|\mathrm{acc}(\mathcal S_{z})-\mathrm{conf}(\mathcal S_{z})\bigr|,
 \label{eq:ece}
\end{equation}
where $\mathcal S$ is the set of evaluated predictions, $\mathcal S_{z}$ the predictions whose confidence falls in bin $z$, and $\mathrm{acc}$ and $\mathrm{conf}$ their mean correctness and mean confidence. A decision type counts as calibrated when its ECE is at most the larger of 2 points and $\mathrm{ECE}_{95}$, where $\mathrm{ECE}_{95}$ is the 95th percentile of the ECE that a perfectly calibrated predictor with the same confidences would show on the same number of predictions. Accuracy differences are tested with McNemar's exact test or a paired bootstrap, under Holm's correction over the 14 tasks.

\subsection{Latency and Infrastructure Optimization}
\begin{figure}[t]
\centering
\includegraphics{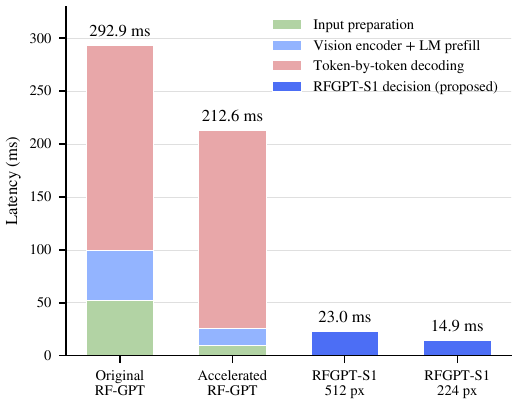}
\caption{Latency of one answer from raw IQ on an H200 GPU, from the original RF-GPT pipeline~\cite{rfgpt} to \model{}. The optimizations shrink input and encoding, and a direct decision removes the decoding that then dominates.}
\label{fig:latency}
\end{figure}

We measure the latency of one answer from raw IQ signals, stage by stage. \model{} returns RF decisions at radio-frame timescales, in as little as 14.9~ms against the 10~ms of a 5G NR frame. It answers 9.2 to 14.3 times faster than the accelerated pipeline writing a 64-token answer, the answer length of the deployment measurement in~\cite{rfgpt}, from the same raw IQ. As Fig.~\ref{fig:latency} shows, it reaches this in two complementary steps. The original pipeline in \cite{rfgpt} spends most of its time outside the prefill, first rendering the spectrogram on the CPU and then writing the answer token by token. The infrastructure of Section~\ref{sec:infra} removes most of the input-preparation and encoding cost but leaves the decoding, which then dominates. The direct decision removes the decoding, so a decision needs only one prefill. With both in place, image resolution becomes the main remaining factor, and a lower resolution shortens the decision time by about a third. The two steps depend on each other: without the faster input path the direct decision would save only the decoding, and without the direct decision every generated token would still need a decoding step.

\subsection{Multiple Local Decisions per Capture}
\label{sec:scene-latency}
\begin{figure}[t]
\centering
\includegraphics{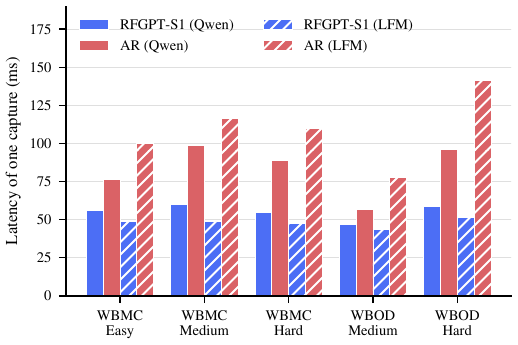}
\caption{Latency of all local decisions of one capture. \model{} beats generating the list on every benchmark and backbone, most where the list is long.}
\label{fig:scene-latency}
\end{figure}
\begin{figure}[t]
\centering
\includegraphics{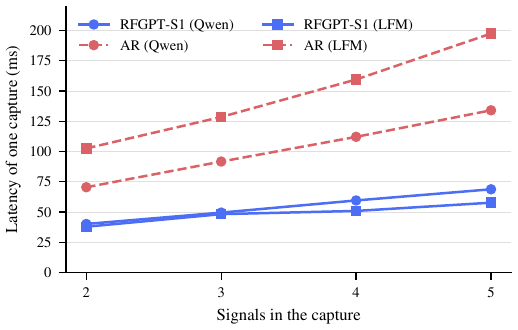}
\caption{Latency of one WBOD-Hard capture by number of signals. The advantage of \model{} grows with the number of signals.}
\label{fig:scene-signals}
\end{figure}

We time all local decisions of a capture against the serial generation of the full list. As Fig.~\ref{fig:scene-latency} shows, \model{} is faster than its backbone writing the list on every local benchmark and on both backbones. As Fig.~\ref{fig:scene-signals} shows, the gap increases with the number of signals. The measurement follows Eq.~\eqref{eq:latency-scene}: the $K$ questions of a capture are sent together, the capture is prepared and encoded once, and each question adds one prefill over the shared RF tokens. Each additional signal adds a few short prefills for \model{} but a full list entry of several tokens for generation, so the advantage rises with the signal count and is largest for the backbone with the slower decoding step, reaching 3.4 times for five signals. Structured answers thus suit \model{}.

\subsection{Throughput under Load}
\label{sec:throughput}
\begin{figure}[t]
\centering
\includegraphics{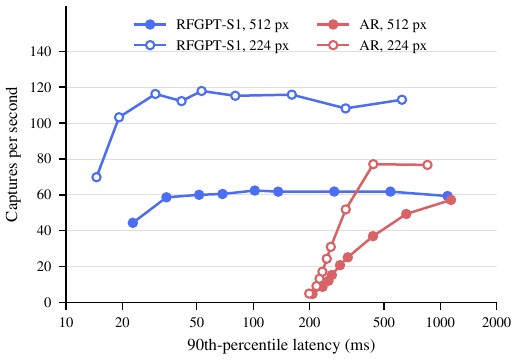}
\caption{Throughput against 90th-percentile latency as requests in flight rise from 1 to 64. \model{} serves more captures within every latency budget below a second.}
\label{fig:throughput}
\end{figure}

We measure how many captures per second each mode serves within a latency budget as the requests in flight grow. Each run keeps a fixed number of requests in flight, from 1 to 64, on one H200 GPU with two CPU cores, and replaces each request as it returns with a new capture given as raw IQ. Each point is the median of three runs. As Fig.~\ref{fig:throughput} shows, \model{} serves more captures than generation within any latency budget below a second, and 3.0 to 3.8 times as many within 300~ms. At 224 pixels it serves about 118 captures per second within 100 ms. A decision is a single prefill, so a few requests in flight already fill the GPU and further requests only wait in the queue. Generation fills the GPU only with many requests in flight, because each decoding step advances every request by one token, and it reaches its own peak only at several hundred milliseconds per answer or more. The serving host must keep pace as well: with one CPU core per GPU, request handling limits the decisions and the GPU waits, whereas two cores let \model{} keep the GPU busy and further cores change nothing. Throughput thus favors \model{} where it matters most: at budgets of a few radio frames, generation serves no capture at all.

\subsection{Deployment on a Workstation GPU}
\label{sec:edge}
\begin{figure}[t]
\centering
\includegraphics{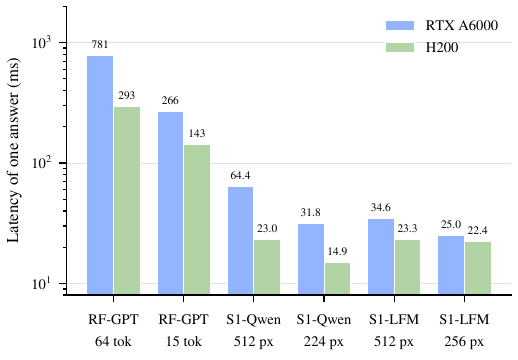}
\caption{Latency of one answer from raw IQ for RF-GPT~\cite{rfgpt} and \model{} on an RTX A6000 and an H200. The advantage of \model{} grows on the slower GPU.}
\label{fig:edge}
\end{figure}

We repeat the single-answer measurement on a workstation-class RTX A6000. As Fig.~\ref{fig:edge} shows, against the original RF-GPT pipeline the speedup grows from 20 times on the H200 to 31 times there, so decisions stay at radio-frame timescales while writing an answer does not. Equation~\eqref{eq:decode-step} predicts this growth: the A6000 has a fraction of the H200's memory bandwidth, so each generated token costs several times more, while the prefill of a decision slows far less, and the measured decoding step matches the equation with the overhead fit on the H200. Even against a short 15-token answer, a decision remains 4.1 to 10.6 times faster. The slower GPU also changes which configuration is fastest: its encoder is limited by compute, so graph replay slows it at 512 pixels, and the smaller LFM2.5-VL-1.6B overtakes Qwen2.5-VL-3B at both image resolutions. The advantage of \model{} is largest where generation is slowest, and the backbone, image resolution, and execution setting should be chosen on the target device.

\subsection{Global and Local Decision Performance}
\begin{figure}[t]
\centering
\includegraphics{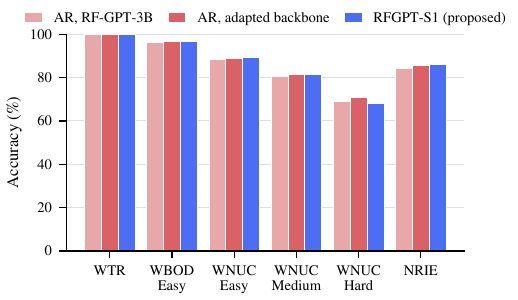}
\caption{Accuracy on the global-decision tasks at 512 pixels. \model{} matches autoregressive generation by RF-GPT-3B~\cite{rfgpt} and by the adapted backbone.}
\label{fig:accuracy-global}
\end{figure}

\begin{figure}[t]
\centering
\includegraphics{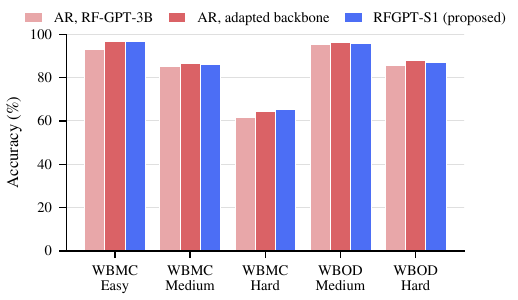}
\caption{Accuracy on the local-decision tasks at 512 pixels. \model{} matches autoregressive generation by RF-GPT-3B~\cite{rfgpt} and by the adapted backbone.}
\label{fig:accuracy-local}
\end{figure}

We compare the accuracy of the head with generation by RF-GPT-3B and by the adapted backbone on every task. As Figs.~\ref{fig:accuracy-global} and~\ref{fig:accuracy-local} show, replacing answer generation with a direct decision preserves the accuracy of the generative RFLM on both global and local decisions. \model{} exceeds generation by RF-GPT-3B on average, with the clearest gains on WBMC and NR information extraction, up to 3.8 points on WBMC-Easy. Against generation by the adapted backbone itself it is within half a point, and the only significant gap after correction for multiple comparisons is the hardest IEEE 802.11be user count. The gain over RF-GPT-3B therefore comes from the additional backbone training of Section~\ref{sec:training}, not from the head. Because each local question is answered independently, a reassembled list can assign the same class to two signals, which lowers the share of fully correct WBMC-Medium lists while the per-signal difference is within noise. The shared head thus adds only an output interface: the last hidden state already contains the information that generation would spell out.

\subsection{Confidence Calibration}
\label{sec:calibration}
\begin{figure}[t]
\centering
\includegraphics{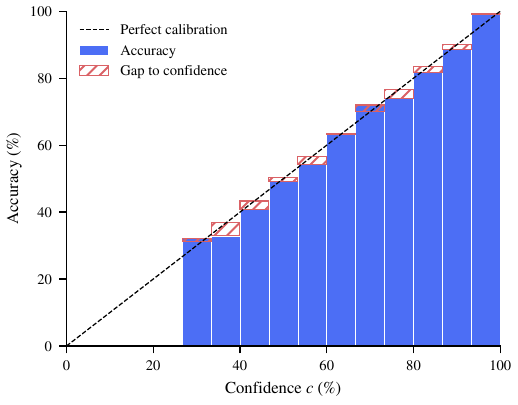}
\caption{Reliability of \model{} on the global decisions at 512 pixels. Its probabilities track accuracy without rescaling.}
\label{fig:calibration-global}
\end{figure}

\begin{figure}[t]
\centering
\includegraphics{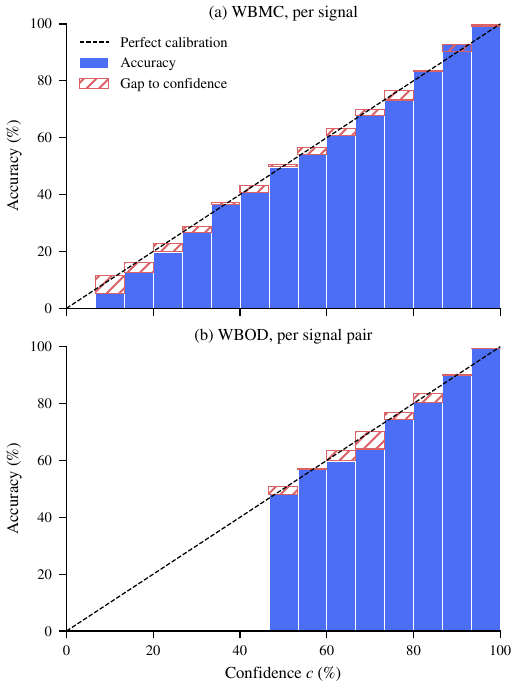}
\caption{Reliability of \model{} on (a) WBMC and (b) WBOD local decisions at 512 pixels. Its probabilities are reliable near certainty, where most answers lie.}
\label{fig:calibration-local}
\end{figure}

We test whether the returned probabilities can be acted on, through calibration. As Figs.~\ref{fig:calibration-global} and~\ref{fig:calibration-local} show, the probabilities returned by the head can be read at face value. Within each confidence bin the observed accuracy is close to the mean confidence $c$ of Eq.~\eqref{eq:decision}, and 15 of the 17 decision types meet the calibration criterion of Section~\ref{sec:setup}. Four in five global decisions carry a confidence above 93\%, and 99.0\% of them are correct. The remaining gaps concentrate on two WLAN user-count decision types, where the head is too confident on some counts and not confident enough on others. This calibration rests on two conditions. The head must be fit on observations the backbone did not see during adaptation, as Section~\ref{sec:training} explains. The backbone itself must also be well calibrated: the answers the adapted backbone generates are similarly calibrated, whereas the benchmark-fine-tuned RF-GPT-3B is overconfident on WLAN counting. Calibration thus depends on the trained backbone and the head-fitting data, not on the head itself.

\subsection{Sim-to-Real Transfer}
\label{sec:sim-to-real}
\begin{table}[t]
\caption{Accuracy (\%) and ECE (points) on over-the-air WTR-SDR captures. One training round on real captures raises \model{} to near-perfect accuracy.}
\label{tab:sim-to-real}
\centering
\footnotesize
\setlength{\tabcolsep}{3pt}
\begin{tabular}{lllrrr}
\toprule
Base model & Training & Resolution & AR & \model{} & ECE \\
\midrule
Qwen2.5-VL-3B & Synthetic & 512 px & 19.70 & 94.99 & 0.89 \\
Qwen2.5-VL-3B & + real & 512 px & 99.67 & 99.78 & 0.17 \\
Qwen2.5-VL-3B & + real & 224 px & 99.45 & 99.56 & 0.23 \\
LFM2.5-VL-1.6B & + real & 512 px & 99.72 & 99.72 & 0.29 \\
LFM2.5-VL-1.6B & + real & 256 px & 99.56 & 99.83 & 0.17 \\
\bottomrule
\end{tabular}
\end{table}

We evaluate \model{} on over-the-air captures, adding a new task to the shared head. We use WTR-SDR, captures recorded with a software-defined radio (SDR) at 17 tuning frequencies and labeled with five classes: a Long Term Evolution (LTE) band, the 5G NR band n78, the 2.4~GHz band tuned to Wi-Fi or to Bluetooth channels, and noise. Every tuning frequency appears in both the 7283 training and the 1817 test captures, as for a deployed sensor that knows where it is tuned. As Table~\ref{tab:sim-to-real} shows, generation by the backbone trained only on synthetic data is at chance level, yet the shared head, fit on its frozen representation, classifies 95.0\% of real captures correctly; their remaining errors mostly confuse the two 2.4~GHz grids, which record the same ambient Wi-Fi. One further adaptation round that adds 70\% of the training captures to the backbone's training mix raises \model{} and generation to near-perfect accuracy on both base models and at both image resolutions, with calibrated confidence and without loss on the synthetic tasks. The head is fit on the remaining 30\%, which the backbone never sees. Performance on real spectrum thus depends on the backbone's training data, and the decision interface extends to a new task by fitting the shared head on its labels.

\subsection{Comparison with Task-Specific Classifiers}
\label{sec:classical}
\begin{table}[t]
\caption{\model{} against task-specific classifiers, accuracy in \% and latency in ms. One shared head answers every task, leads on structured decisions and calibration, and decides within a few radio frames.}
\label{tab:classical}
\centering
\footnotesize
\setlength{\tabcolsep}{2.6pt}
\begin{tabular}{lrrrrrr}
\toprule
Model & Global & WBMC-M & WBMC-H & Calib. & ms & Params \\
\midrule
\model{} & 86.9 & 86.3 & 65.2 & 12/14 & 23.0 & 3.75B \\
ResNet-18, MT & 87.2 & 63.2 & 45.9 & 5/14 & 2.6 & 11.4M \\
ResNet-50, MT & 88.9 & 75.4 & 57.3 & 5/14 & 4.1 & 24.4M \\
ResNet-101, MT & 89.1 & 83.6 & 61.8 & 6/14 & 7.3 & 43.4M \\
\bottomrule
\end{tabular}
\end{table}

We compare \model{} with task-specific classifiers trained on the same labels. They are multitask (MT) ResNets with one shared feature extractor and one head per global decision type and per WBMC signal position. Every model is restricted to the same permitted answers, scored with the same metrics, and timed from the same raw IQ on an H200, and calibration is counted on raw probabilities; Global is the mean accuracy over the 11 global decision types. As Table~\ref{tab:classical} shows, the classifiers are faster and match \model{} on the global decisions, but they pay for this speed with three drawbacks that matter in a control loop. First, their task set is fixed at training: each decision type and each signal position needs a head of its own, so WBOD's pair decisions or any new question would need new heads and retraining, whereas one shared head answers every decision type through its question and the same RFLM answers any other question by generation. Second, without a question that names the signal, a position head must infer which signal it refers to, and every classifier trails \model{} on WBMC-Medium (M) and WBMC-Hard (H). Third, their probabilities cannot be acted on as returned: they are calibrated on at most 6 of the 14 decision types, against 12 for \model{}. Their speed adds little for control loops that act within a few radio frames, a budget \model{} already meets. Its head is a linear layer like the classifiers' heads, so these advantages come from the RFLM's state.

\subsection{Base Model Ablation}
\label{sec:base-model}
\begin{table}[t]
\caption{Accuracy (\%), calibration, and latency (ms) of \model{} on two base models. The conversion is model-agnostic.}
\label{tab:base-model}
\centering
\footnotesize
\setlength{\tabcolsep}{3.5pt}
\begin{tabular}{llrrrr}
\toprule
Base model & Resolution & \model{} & AR & Calib. & ms \\
\midrule
Qwen2.5-VL-3B & 512 px & 85.14 & 85.51 & 15/17 & 23.0 \\
Qwen2.5-VL-3B & 224 px & 83.14 & 83.77 & 15/17 & 14.9 \\
LFM2.5-VL-1.6B & 512 px & 87.21 & 87.55 & 14/17 & 23.3 \\
LFM2.5-VL-1.6B & 256 px & 84.87 & 85.35 & 11/17 & 22.4 \\
\bottomrule
\end{tabular}
\end{table}

We apply the same procedure and data to a second base model, LFM2.5-VL-1.6B~\cite{amini2025lfm2}, which pairs a hybrid convolution-attention language model with a SigLIP2 vision encoder~\cite{tschannen2025siglip}. It runs at 512 and 256 pixels, which give 256 and 64 RF tokens in Eq.~\eqref{eq:token-count}, so its lower resolution carries as many RF tokens as 224 pixels on Qwen2.5-VL-3B. Both base models are timed from raw IQ on the same H200 node. As Table~\ref{tab:base-model} shows, both reach the accuracy of generation through the same conversion: LFM2.5-VL-1.6B answers every decision of the Qwen-based model and is within half a point of generation on its own backbone on average. The two differ mainly in calibration, which is weaker for LFM2.5-VL-1.6B on the NR extraction and WLAN counting decisions. Its lower resolution also saves little time on the H200, because the serving engine compiles its encoder without graph replay, leaving the encoder cost nearly flat in the number of RF tokens. The shared head and its conversion are thus not tied to one architecture, but calibration and the choice of image resolution must be checked for each base model.

\section{Conclusions}
\label{sec:conclusion}
This paper presented RFGPT-S1, a system-one RFLM that reads typed decisions and their probabilities from the last hidden state instead of writing answers. One shared head answers global and indexed local questions, and a two-stage conversion turns an existing RFLM into such a decision model. Together with an optimized input and encoding path, the shared head returns RF decisions at radio-frame timescales with the accuracy of generation, and its probabilities are calibrated well enough to act on confident answers and defer the rest. On structured decisions, this linear head is also more accurate than task-specific classifiers trained end to end. These results suggest that, for questions with a finite answer space, an RFLM's knowledge already resides in its last hidden state and generation only spells it out, so the language interface rather than the model sets the latency. Because the gain grows with the answer length and with the cost of each decoding step, it is largest for structured answers and on memory-limited devices, the conditions under which networks deploy perception. Future work will study how system one and system two can collaborate and how system two can teach system one. It will also examine whether RF encoders that learn their own tokens from IQ samples can serve system-one decisions, and how system-one perception can be built into the control loops of AI-native networks.

\bibliographystyle{IEEEtran}
\bibliography{references}
\end{document}